\documentclass[letterpaper,twoside]{article}
\usepackage[textwidth=140mm,textheight=222mm,inner=34.95mm,top=26mm]{geometry}
\usepackage[boxed]{algorithm2e}
\usepackage{amsthm}
\usepackage{comment}
\newtheorem{theorem}{Theorem}
\newtheorem{lemma}{Lemma}
\title{Faster Algorithms for Induced Subgraph Pattern Listing}

\author{
    Priyanshi Agrawal,
    IIT Gandhinagar\\
    \texttt{agrawalpriyanshi15@gmail.com}
    \and
    Balagopal Komarath,
    IIT Gandhinagar\\
    \texttt{bkomarath.rbgo.in}
}

\begin{document}
\maketitle

\section*{Abstract}

    We give deterministic, output-sensitive algorithms for listing uncolored induced paths $P_\ell$ in simple, connected, undirected graphs $G=(V,E)$.
    Standard pattern enumeration methods pay a high cost for exploring candidate paths that fail due to unwanted chords or triangles.
    To overcome this obstacle, we introduce two core algorithmic primitives: (1) a Suffix Set-Difference Engine that glues sorted neighborhood lists into a string index to report symmetric differences $A \triangle B$ in $O(1 + |A \triangle B|)$ time via Longest Common Extension (LCE) queries, and (2) an Incomparability Witness Primitive that uses gap pointers on inverted lists to charge the discovery of exclusive difference pairs directly to their non-empty Cartesian products.
    Using these primitives, we list all induced $P_3$'s in $O(m + p_3(G))$ deterministic time and $O(m)$ space, completely eliminating the triangle-scanning penalty.
    For $P_4$, we achieve optimal linear time $O(m + q)$ for endpoint- or internal-rooted $P_4$'s, an optimal $O(m + p_4(G))$ bound for split graphs, and a subquadratic overhead bound $O(\min\{nm, m^{5/3}\} + p_4(G))$ for general graphs.
    For $P_5$, we achieve $O(m^2 + p_5(G))$ time in general graphs, $O(m^{3/2} + p_5(G))$ in bipartite graphs, and $O(m^{3/2}\sqrt{\kappa+1} + p_5(G))$ in triangle-free graphs of degeneracy $\kappa$, which is $O(m^{7/4}+p_5(G))$.
    For fixed path lengths, we list odd paths $P_{2k+1}$ in $O_k(m^k + p_{2k+1}(G))$ time and even paths $P_{2k}$ in $O_k(\min\{nm^{k-1}, m^{k-(k-1)/(2k-1)}\} + p_{2k}(G))$ time.
    All algorithms execute in linear working space $O(m)$ with outputs streamed, matching or improving existing listing bounds across all path lengths.

\section{Introduction}
Given a simple, connected, undirected graph, we want to list every induced path on a fixed number of vertices exactly once.
An induced $P_3$ consists of two edges that share a middle vertex and whose other endpoints are nonadjacent.
A direct search through pairs of incident edges must also examine triangles, which can occur even in graphs with no induced $P_3$.

Our approach compares the closed neighborhoods of the endpoints of each edge.
Each vertex that belongs to exactly one of these neighborhoods extends the edge to an induced $P_3$.
A shared string index lets us skip consecutive common neighbors and spend time proportional to the number of differences reported.

\subsection{Main results}
Throughout, $G=(V,E)$ is a simple, connected, undirected graph with $n=|V|$ and $m=|E|$, and $p_j(G)$ denotes the number of its uncolored induced $P_j$ copies.
Let $\kappa$ denote the degeneracy of $G$.
For $n=1$, every path considered here has an empty output, which is returned in constant time and space.
Henceforth assume $n\ge 2$, so connectedness gives $m\ge n-1$ and $n\le m+1\le 2m$.
We obtain the following deterministic listing bounds, where $k\ge 2$ is fixed and $O_k$ allows constants depending on $k$.
\begin{itemize}
    \item For $P_3$, the running time is $O(m+p_3(G))$ (Theorem~\ref{thm:p3}).
    \item For $P_4$, the running time is $O(\min\{nm,m^{5/3}\}+p_4(G))$ in general graphs, $O(m+p_4(G))$ in split graphs, and $O(m+q)$ for either prescribed root role, where $q$ counts the paths satisfying that role (Theorem~\ref{thm:p4}).
    \item For $P_5$, the running time is $O(m^2+p_5(G))$ in general graphs, $O(m^{3/2}+p_5(G))$ in bipartite graphs, and $O(m^{3/2}\sqrt{\kappa+1}+p_5(G))$ in triangle-free graphs.
    \item For fixed odd and even path lengths, the running times are
    \[
        O_k(m^k+p_{2k+1}(G))
    \]
    for $P_{2k+1}$ and
    \[
        O_k(\min\{nm^{k-1},m^{k-(k-1)/(2k-1)}\}+p_{2k}(G))
    \]
    for $P_{2k}$.
\end{itemize}
All these algorithms use $O_k(m)$ working space, with an absolute constant for $P_3$, $P_4$, and $P_5$.

\section{Preliminaries}
For $v\in V$, let $N(v)=\{u\in V:uv\in E\}$ be its open neighborhood and let $N[v]=N(v)\cup\{v\}$ be its closed neighborhood.
An uncolored induced copy of $P_j$ is a $j$-element vertex set whose induced subgraph is a path.
For $P_3$, we represent each copy by a triple $(a,b,c)$ with edges $ab,bc\in E$ and $ac\notin E$, where $b$ is its unique middle vertex and $a<c$ in the fixed vertex order.
For two sets $A,B$, their symmetric difference is $A\triangle B=(A\setminus B)\cup(B\setminus A)$.

\subsection{Computational model}
The input consists of adjacency lists with vertex identifiers in $\{1,\ldots,n\}$, stored on a word RAM with $\Theta(\log(n+2))$-bit words.
The time bound includes reading the input, building the index, enumerating and filtering candidates, and writing the output.
We write each output path to a stream and measure working space in words, excluding that stream.

\subsection{Suffix arrays and queries}
Let $T[1..L]$ be a string over a totally ordered alphabet, and let $T[p..L]$ denote the suffix starting at position $p$.
The \emph{suffix array} $\mathrm{SA}[1..L]$ stores the starting positions of the suffixes in lexicographic order, so $\mathrm{SA}[i]$ is the starting position of the $i$th suffix in that order.
The \emph{inverse rank array} $\mathrm{rank}[1..L]$ maps each starting position to its suffix rank, so $\mathrm{rank}[\mathrm{SA}[i]]=i$.

The \emph{longest common extension} (LCE) $\mathrm{LCE}(p,q)$ is the length of the longest common prefix of $T[p..L]$ and $T[q..L]$.
The \emph{longest common prefix array} $\mathrm{LCP}[2..L]$ stores these lengths for adjacent suffixes in lexicographic order, with $\mathrm{LCP}[i]=\mathrm{LCE}(\mathrm{SA}[i-1],\mathrm{SA}[i])$ for $2\le i\le L$.
A \emph{range minimum query} (RMQ) on an array $A$ takes a nonempty interval $[a,b]$ of array indices and returns an index in $[a,b]$ at which $A$ attains its minimum over that interval.

\section{Previous bounds}
\paragraph{$P_3$ listing.}
Ho\`ang et al. give an induced-path extension algorithm with running time $O(m^{3/2}+p_3(G))$ after input handling~\cite[Theorem~2]{hoang2013}.
Its analysis charges failed extensions to triangles.
On connected inputs, their second algorithm takes $O(m+p_3(G)+p_{\overline{3}}(G))$ time, where $p_{\overline{3}}(G)$ counts induced copies of a single edge and an isolated vertex~\cite[Theorem~3]{hoang2013}.

\paragraph{$P_4$ listing.}
Ho\`ang et al.~\cite[Theorem~1]{hoang2013} give an $O(m^2)$ listing bound for $P_4$ on connected graphs.
Their algorithm based on the central edge of the path takes $O(nm+p_4(G)+c_4(G))$ time, where $c_4(G)$ counts induced four-cycles, and the corresponding bounds for $C_4$-free and paw-free graphs are $O(nm+p_4(G))$~\cite[Section~3.2]{hoang2013}.
They ask whether all induced $P_4$ copies in an arbitrary graph can be listed in $O(n^3+p_4(G))$ time.
Our general bound satisfies this running time and has overhead at most $O(m^{5/3})$.

\section{Tools and construction}

\subsection{Linear-Time Neighborhood Preprocessing and Closed Neighborhoods}
\paragraph{Open neighborhoods.}
Represent each edge $uv\in E$ by the ordered pairs $(u,v)$ and $(v,u)$.
Radix-sort the $2m$ pairs by applying stable counting sort first to the second coordinate and then to the first coordinate, using the identifier range $\{1,\ldots,n\}$ in each pass.
For each vertex $v$, the pairs with first coordinate $v$ form a contiguous block whose second coordinates list $N(v)$ in increasing order.
Constructing and sorting the pairs and identifying the blocks takes $O(m)$ time and space.

\paragraph{Closed neighborhoods.}
Scan each sorted list $N(v)$ and copy it into a new list, inserting $v$ before the first identifier greater than $v$, or appending it if no such identifier exists.
The resulting lists represent $N[v]=N(v)\cup\{v\}$ in sorted order and contain $2m+n$ entries in total, so their construction takes $O(m)$ time and space.

\subsection{String Representation and Suffix Structures}

\paragraph{Concatenation.}
For the vertices $v_1,\ldots,v_n$ in identifier order, concatenate their sorted closed neighborhoods into
\[
    T=N[v_1]\$_1\,N[v_2]\$_2\cdots N[v_n]\$_n,
\]
where $\$_i$ is a separator with identifier $n+i$.
The total length is $L=\sum_{i=1}^n (|N[v_i]|+1)=2m+2n$, and the alphabet consists of the integers $1,\ldots,2n$.
Each separator occurs exactly once, so when comparing suffixes at distinct text positions, a separator differs from the symbol at the corresponding position in the other suffix.
Thus a common prefix of suffixes starting within neighborhood lists ends before the first separator reached and stays within both lists.
Record the starting position of each list while writing $T$.

\begin{lemma}[Linear-time suffix index construction]
Given the sorted closed neighborhoods, the string $T$, the list starting positions, and the arrays $\mathrm{SA}$, $\mathrm{rank}$, and $\mathrm{LCP}$ can be constructed in $O(m)$ deterministic time and $O(m)$ words of space.
\end{lemma}
\begin{proof}
Writing $T$ and recording the starting positions takes $O(L)$ time and space.
The alphabet has size $2n\le L$, so the DC3 algorithm of K\"arkk\"ainen and Sanders~\cite{karkkainen2006} constructs $\mathrm{SA}$ in $O(L)$ time and space.
Construct the inverse rank array by setting $\mathrm{rank}[\mathrm{SA}[i]]=i$ for each $i$, and compute $\mathrm{LCP}$ using Kasai et al.'s algorithm~\cite{kasai2001}.
Both steps take $O(L)$ time and space, and $L=2m+2n=O(m)$ by connectedness.
\end{proof}

\subsection{The LCE Engine and Constant-Time Difference Iterator}

\paragraph{Longest common extensions.}
Build a static Fischer--Heun range minimum query structure over $\mathrm{LCP}[2..L]$ in $O(L)$ time and $O(L)$ words of space~\cite{fischer2011}.
For distinct positions $p$ and $q$, let $r$ and $s$ be their suffix ranks in increasing order, so
\[
    \mathrm{LCE}(p,q)=\min_{r<i\le s}\mathrm{LCP}[i]
    =\mathrm{LCP}[\mathrm{RMQ}(r+1,s)].
\]
All suffixes with a given prefix occupy a contiguous interval in lexicographic order, and a prefix shared by every adjacent pair in an interval is shared by its two extreme suffixes.
Two rank lookups and one RMQ answer each such query in $O(1)$ time, and $\mathrm{LCE}(p,p)=L-p+1$.

\paragraph{Symmetric difference iterator.}
For $u\ne v$, merge the sorted lists for $N[u]$ and $N[v]$ with one pointer per list and use LCE queries to skip common runs~\cite[Section~4.1]{gagie2026}.
If both pointers are at vertex identifiers, compute $k=\mathrm{LCE}(p,q)$ for their text positions $p$ and $q$ and advance both pointers by $k$ in $O(1)$ time.
The distinct separators ensure that this advance stays within the lists or stops at a separator.
If both lists still have entries, report the smaller current identifier and its side, then advance its pointer by one.
If exactly one list has entries, report and advance its current identifier, and if neither list has entries, terminate.
For $u=v$, return the empty iterator immediately.

\begin{lemma}[Symmetric difference query]\label{lem:symmetric-difference-query}
After $O(m)$ preprocessing, the iterator reports $N[u]\triangle N[v]$ with the side of each element in $O(1+|N[u]\triangle N[v]|)$ time using $O(m)$ working space in total.
\end{lemma}
\begin{proof}
At the start of each round, the symmetric difference of the remaining lists consists exactly of the unreported elements.
Skipping a common prefix preserves this invariant, and if both lists still have entries, their next identifiers differ by maximality of the skipped prefix.
The smaller identifier is absent from the other remaining list by sortedness, so reporting and removing it preserves the invariant.
When one list is exhausted, every entry in the remaining list belongs to the difference, and termination with both lists exhausted completes the report.
Each round takes $O(1)$ time and either reports one element or terminates.
The iterator uses $O(1)$ additional words, and the shared index and its construction use $O(L)=O(m)$ words and $O(m)$ preprocessing time.
\end{proof}

\section{Listing induced $P_3$ paths}
\begin{theorem}[Main result for $P_3$]\label{thm:p3}
All uncolored induced $P_3$ paths in a simple, connected, undirected graph $G$ can be listed deterministically in $O(m+p_3(G))$ time and $O(m)$ working space.
\end{theorem}

\subsection{The Optimal $P_3$ Listing Algorithm}
Algorithm~\ref{alg:optimal-p3-listing} uses the preprocessed iterator from Lemma~\ref{lem:symmetric-difference-query}.
The query $\mathrm{Difference}(u,v)$ yields pairs $(w,s)$ with $w\in N[u]\triangle N[v]$, where $s\in\{u,v\}$ is the vertex whose closed neighborhood contains $w$.

\begin{algorithm}[H]
    \DontPrintSemicolon
    \caption{Optimal-$P_3$-Listing}\label{alg:optimal-p3-listing}
    \KwIn{A simple, connected, undirected graph $G=(V,E)$ and the preprocessed LCE-based difference iterator.}
    \KwOut{All induced $P_3$ paths as triples with endpoints in increasing order.}
    \ForEach{unordered edge $uv\in E$}{
        \ForEach{$(w,s)$ yielded by $\mathrm{Difference}(u,v)$}{
            \eIf{$s=u$}{
                \If{$v<w$}{emit $(v,u,w)$\;}
            }{
                \If{$u<w$}{emit $(u,v,w)$\;}
            }
        }
    }
\end{algorithm}

\begin{proof}[Correctness of Algorithm~\ref{alg:optimal-p3-listing}]
For any edge $uv$, we have $u\in N(v)$ and $v\in N(u)$, so both endpoints belong to $N[u]\cap N[v]$.
The iterator skips them as common entries, so every reported $w$ is distinct from $u$ and $v$.
If $w\in N[u]\setminus N[v]$, then $w\ne u$ gives $uw\in E$, and $w\notin N[v]$ gives $vw\notin E$.
Thus $v-u-w$ is induced, and the symmetric case gives the induced path $u-v-w$.

For an induced path $a-b-c$ with $a<c$, the query on $ab$ reports $c\in N[b]\setminus N[a]$ and the query on $bc$ reports $a\in N[b]\setminus N[c]$.
These are the only possible encounters because the queried edge must be one of the two edges of the path, and each query reports its witness once.
The encounter at $ab$ emits $(a,b,c)$ because $a<c$, while the encounter at $bc$ fails the test $c<a$.
\end{proof}

\paragraph{Time and space.}
Before the endpoint-order test, each reported difference element corresponds to an induced $P_3$ and one of its edges, and each induced $P_3$ contributes one element at each of its two edges.
Hence
\begin{equation}\label{eq:p3-differences}
    \sum_{uv\in E}|N[u]\triangle N[v]|=2p_3(G).
\end{equation}
By Lemma~\ref{lem:symmetric-difference-query}, preprocessing takes $O(m)$ time and the queries, order tests, and output writes take $O(m+p_3(G))$ time in total.
The algorithm streams its triples and uses $O(m)$ working space, including the shared index.
The resulting $O(m+p_3(G))$ time bound is linear in the combined size of the adjacency-list input and the output stream, as claimed in Theorem~\ref{thm:p3}.

\section{Listing induced $P_4$ paths}
An induced $P_4$ is an ordered path $v_1-v_2-v_3-v_4$ on four distinct vertices with edges precisely between consecutive vertices, considered up to reversal.
The vertices $v_1$ and $v_4$ are its \emph{endpoints}, and $v_2$ and $v_3$ are its \emph{internal vertices}, of degrees one and two in the path, respectively.
For a graph $F$ and a root vertex $r\in V(F)$, let $q_{\mathrm{end}}(F,r)$ and $q_{\mathrm{int}}(F,r)$ count the induced $P_4$ copies in $F$ in which $r$ is an endpoint and an internal vertex, respectively.
A split graph admits a partition of its vertices into a clique and an independent set.

\begin{theorem}[Main results for $P_4$]\label{thm:p4}
The following deterministic listing bounds hold for induced $P_4$ copies in the connected host $G$, each using $O(m)$ working space.
\begin{enumerate}
    \item In general connected graphs, all copies can be listed in $O(\min\{nm,m^{5/3}\}+p_4(G))$ time.
    \item For a prescribed vertex $r\in V$, all copies in which $r$ is an endpoint or an internal vertex can be listed in $O(m+q_{\mathrm{end}}(G,r))$ and $O(m+q_{\mathrm{int}}(G,r))$ time, respectively.
    \item In split graphs, all copies can be listed in $O(m+p_4(G))$ time.
\end{enumerate}
\end{theorem}

\subsection{Endpoint-Rooted $P_4$ Listing Subroutine}\label{sec:p4end}
The two rooted routines accept any simple undirected graph $F=(V_F,E_F)$ with $n_F=|V_F|$ vertices, $m_F=|E_F|$ edges, and local identifiers in $\{1,\ldots,n_F\}$.
Write $N_F$ for its neighborhoods.
A residual graph $F$ may be disconnected, and its size satisfies $n_F+m_F\le n+m=O(m)$ whenever it is an induced subgraph of $G$.
The sorting and indexing constructions on $F$ take $O(n_F+m_F)$ time and space.
When $F$ is a residual graph, its local identifiers are mapped back to the identifiers in $G$ before reporting a path.

Fix a root vertex $r\in V_F$.
Define
\[
    Y=N_F(r),\qquad R=V_F\setminus N_F[r],\qquad
    L_v=N_F(v)\cap Y\quad(v\in R).
\]
In every induced path $r-y-z-b$, the vertex $y$ belongs to $Y$ and the vertices $z,b$ belong to $R$.
Build a shared LCE-based difference index for the sorted lists $(L_v:v\in R)$ using the preceding suffix and RMQ construction, with a distinct separator for each list, including empty lists.
The proof of Lemma~\ref{lem:symmetric-difference-query} applies to these lists because it uses only their sorted order and the separators.
For each unordered edge $zb\in E(F[R])$, the query $\mathrm{Difference}(z,b)$ yields pairs $(y,s)$, where $y\in L_z\triangle L_b$ and $s\in\{z,b\}$ identifies the list containing $y$.

\begin{algorithm}[H]
    \DontPrintSemicolon
    \caption{Endpoint-Rooted-$P_4$}\label{alg:p4end}
    \KwIn{A simple undirected graph $F=(V_F,E_F)$ and a root vertex $r\in V_F$.}
    \KwOut{All induced $P_4$ paths with endpoint $r$, oriented from $r$.}
    $Y\gets N_F(r)$, $R\gets V_F\setminus N_F[r]$\;
    \If{$|R|<2$}{\Return\;}
    Compute the sorted lists $L_v\gets N_F(v)\cap Y$ for $v\in R$\;
    Build a difference index for $(L_v:v\in R)$\;
    \ForEach{unordered edge $zb\in E(F[R])$}{
        \ForEach{$(y,s)$ yielded by $\mathrm{Difference}(z,b)$}{
            \eIf{$s=z$}{
                emit $(r,y,z,b)$\;
            }{
                emit $(r,y,b,z)$\;
            }
        }
    }
\end{algorithm}

\begin{lemma}[Endpoint-rooted listing]\label{lem:p4end}
Algorithm~\ref{alg:p4end} lists each induced $P_4$ in $F$ having $r$ as an endpoint exactly once in $O(n_F+m_F+q_{\mathrm{end}}(F,r))$ deterministic time and $O(n_F+m_F)$ working space.
\end{lemma}
\begin{proof}
For an edge $zb\in E(F[R])$ and a witness $y\in L_z\setminus L_b$, the vertices $r,y,z,b$ are distinct because $\{r\}$, $Y$, and $R$ are pairwise disjoint and $z\ne b$.
The pairs $ry,yz,zb$ are edges, whereas $rz,rb$ are nonedges by the definition of $R$ and $yb$ is a nonedge since $y\notin L_b$ and $y\in Y$.
Thus $(r,y,z,b)$ is an induced $P_4$, and $y\in L_b\setminus L_z$ yields $(r,y,b,z)$ by exchanging $z$ and $b$.

Conversely, each induced path with endpoint $r$ has a unique orientation $r-y-z-b$ starting at $r$.
Its final edge $zb$ belongs to $E(F[R])$ and its second vertex satisfies $y\in L_z\setminus L_b$, so the query on that edge reports the path.
The path determines both the queried edge and the exclusive difference witness uniquely, so it is emitted exactly once.
Consequently,
\[
    \sum_{zb\in E(F[R])}|L_z\triangle L_b|=q_{\mathrm{end}}(F,r).
\]

Mark $Y$ and $R$, sort the open neighborhoods, and filter the lists using the marks for $Y$, all in $O(n_F+m_F)$ time and space.
Each edge between $Y$ and $R$ contributes exactly one list entry, so $\sum_{v\in R}|L_v|\le m_F$.
Including the separators, the concatenation has length at most $m_F+n_F$ over an integer alphabet of size at most $2n_F$, and the suffix and RMQ structures therefore take $O(n_F+m_F)$ time and space to construct.
Scan the input edges once and query exactly those with both endpoints in $R$, so the scan takes $O(n_F+m_F)$ time and the difference queries and output writes take $O(m_F+q_{\mathrm{end}}(F,r))$ time by the identity above.
Streaming the output and retaining one shared index gives the stated working-space bound.
\end{proof}

\subsection{Internal-Rooted $P_4$ Listing Subroutine}\label{sec:p4int}
Fix a vertex $r\in V_F$ as an internal vertex of the path and define
\[
    Y=N_F(r),\qquad R=V_F\setminus N_F[r],\qquad
    L_a=N_F(a)\cap R\quad(a\in Y).
\]
Every induced path with $r$ as an internal vertex has a unique orientation $a-r-b-z$, where $a,b\in Y$, $ab\notin E_F$, and $z\in R$.
Build a shared LCE-based difference index for the sorted lists $(L_a:a\in Y)$.
As before, $\mathrm{Difference}(a,b)$ reports each $z\in L_a\triangle L_b$ with the side $s\in\{a,b\}$ of its unique containing list.

\paragraph{Equality classes.}
Let $p_a$ be the starting position of $L_a$ in the concatenated string, and radix-sort the vertices of $Y$ by the pair $(|L_a|,\mathrm{rank}[p_a])$.
Among lists of equal length, all lists with identical contents are contiguous in this order because suffixes sharing a fixed prefix form an interval in suffix-array order.
Consecutive lists $L_a,L_b$ of length $\ell$ belong to the same class exactly when $\mathrm{LCE}(p_a,p_b)\ge\ell$, and all empty lists form one class.
This yields an array $A[1..|Y|]$ in which each equality class occupies a contiguous interval, together with an array $e$ storing the last index of the class containing each $A[i]$.
Both arrays are constructed in $O(n_F+m_F)$ time and space by counting sort and a linear scan using constant-time LCE queries.

If $L_a=L_b$, then $L_a\triangle L_b=\emptyset$, so the pair $\{a,b\}$ admits no witness for an induced $P_4$ with internal vertex $r$.
For each $a=A[i]$, enumerate only vertices $b=A[j]$ with $j>e[i]$, thereby skipping the entire equality class of $a$ and visiting each unordered vertex pair from distinct classes exactly once.
Mark $N_F(a)$ before the inner loop to test $ab\notin E_F$ in constant time.

\begin{algorithm}[H]
    \DontPrintSemicolon
    \caption{Internal-Rooted-$P_4$}\label{alg:p4int}
    \SetAlgoLongEnd
    \KwIn{A simple undirected graph $F=(V_F,E_F)$ and a root vertex $r\in V_F$.}
    \KwOut{All induced $P_4$ paths with internal vertex $r$.}
    $Y\gets N_F(r)$, $R\gets V_F\setminus N_F[r]$\;
    \If{$|Y|<2$}{\Return\;}
    Compute the sorted lists $L_a\gets N_F(a)\cap R$ for $a\in Y$\;
    Build a difference index for $(L_a:a\in Y)$\;
    Construct the equality-class arrays $A$ and $e$\;
    Initialize $M[v]\gets 0$ for every $v\in V_F$\;
    \For{$i=1,\ldots,|Y|$}{
        $a\gets A[i]$\;
        \ForEach{$v\in N_F(a)$}{$M[v]\gets a$\;}
        \For{$j=e[i]+1,\ldots,|Y|$}{
            $b\gets A[j]$\;
            \If{$M[b]\ne a$}{
                \ForEach{$(z,s)$ yielded by $\mathrm{Difference}(a,b)$}{
                    \eIf{$s=b$}{
                        emit $(a,r,b,z)$\;
                    }{
                        emit $(b,r,a,z)$\;
                    }
                }
            }
        }
    }
\end{algorithm}

\begin{lemma}[Internal-rooted listing]\label{lem:p4int}
Algorithm~\ref{alg:p4int} lists each induced $P_4$ in $F$ having $r$ as an internal vertex exactly once in $O(n_F+m_F+q_{\mathrm{int}}(F,r))$ deterministic time and $O(n_F+m_F)$ working space.
\end{lemma}
\begin{proof}
For a queried pair $\{a,b\}$ and $z\in L_b\setminus L_a$, the vertices $a,r,b,z$ are distinct, the pairs $ar,rb,bz$ are edges, and $ab,rz,az$ are nonedges by the adjacency test, the definition of $R$, and the exclusive difference, respectively.
Thus $(a,r,b,z)$ is induced, and $z\in L_a\setminus L_b$ gives $(b,r,a,z)$ symmetrically.
Conversely, an induced path $a-r-b-z$ determines the nonadjacent pair $\{a,b\}\subseteq Y$ and the witness $z\in L_b\setminus L_a$.
The two lists belong to distinct classes, so the pair is visited exactly once and its witness is reported once with the correct side.
Consequently,
\[
    \sum_{\{a,b\}\subseteq Y,\,ab\notin E_F}|L_a\triangle L_b|
    =q_{\mathrm{int}}(F,r).
\]

As in the endpoint-rooted routine, each edge between $Y$ and $R$ contributes once to $\sum_{a\in Y}|L_a|\le m_F$, so constructing the lists, the difference index, and the equality classes costs $O(n_F+m_F)$ time and space.
The marking array is initialized once, and each outer iteration uses the distinct identifier $a$ as its mark, giving total marking time $O(n_F+\sum_{a\in Y}|N_F(a)|)=O(n_F+m_F)$.
Among the visited cross-class pairs, at most $m_F$ are adjacent, while each nonadjacent pair yields at least one witness because its lists differ.
The number of such nonadjacent pairs and the total number of witnesses are therefore bounded by $q_{\mathrm{int}}(F,r)$.
By Lemma~\ref{lem:symmetric-difference-query}, the pair visits, queries, and output writes take $O(m_F+q_{\mathrm{int}}(F,r))$ time in total.
The shared index, class arrays, and marking array occupy $O(n_F+m_F)$ words, and the outputs are streamed.
\end{proof}

\subsection{Optimal $P_4$ Listing in Split Graphs}\label{sec:p4split}
Let $G=(V,E)$ be a split graph with a partition $V=K\cup I$, where $K\cap I=\emptyset$, $K$ is a clique, and $I$ is an independent set.
Every induced $P_4$ contains at most two vertices of $K$ because it is triangle-free, and at most two vertices of $I$ because its independence number is two.
It therefore contains exactly two vertices from each part.
The two clique vertices must be consecutive on the path, and if they formed a terminal edge, the other terminal edge would have both endpoints in $I$.
Consequently, the clique vertices are precisely the internal vertices, and the independent-set vertices are precisely the endpoints.

\paragraph{Reduction to incomparable neighborhoods.}
For each $u\in K$, define $S_u=N(u)\cap I$.
For distinct $u,v\in K$ and $a,b\in I$, the tuple $(a,u,v,b)$ is an induced $P_4$ if and only if
\[
    a\in S_u\setminus S_v,\qquad b\in S_v\setminus S_u.
\]
Indeed, $uv\in E$ by the clique property, the exclusive differences guarantee the edges $au,vb$ and the nonedges $av,ub$, and $ab\notin E$ by independence.
The two differences are disjoint, ensuring $a\ne b$.
Thus the task reduces to reporting the Cartesian products of the two exclusive differences for every unordered pair of incomparable neighborhoods, giving
\begin{equation}\label{eq:split-p4-products}
    p_4(G)=\sum_{\{u,v\}\subseteq K}
    |S_u\setminus S_v|\,|S_v\setminus S_u|.
\end{equation}

\paragraph{Identifying incomparable pairs.}
Order the clique vertices $u_1,\ldots,u_h$ by nondecreasing $|S_{u_i}|$, breaking ties by vertex identifier, and abbreviate $S_i=S_{u_i}$.
For $i<j$, the condition $S_i\setminus S_j\ne\emptyset$ implies $S_j\setminus S_i\ne\emptyset$ by the cardinality order.
For each $x\in I$, construct its inverted list of ranks $B_x=\{i:x\in S_i\}$ in increasing order.
Process the sets in rank order and append each occurrence to its inverted list.
Decompose each inverted list into maximal consecutive runs and store the nonempty intervals of missing ranks between runs and after the final run.
For each occurrence $i\in B_x$, store a pointer to the first missing interval after its run, with subsequent intervals linked in increasing order.
These pointers are constructed by one scan of each inverted list, and following them enumerates precisely the ranks $j>i$ for which $x\in S_i\setminus S_j$, with constant amortized time per reported rank and constant initialization time.
For a fixed $i$, mark each rank reached from an occurrence $x\in S_i$ with the timestamp $i$.
A rank $j>i$ is marked exactly when the two neighborhoods are incomparable, so a symmetric-difference query is required only for marked ranks.

\begin{algorithm}[H]
    \DontPrintSemicolon
    \SetAlgoLongEnd
    \caption{Split-Graph-$P_4$}\label{alg:p4split}
    \KwIn{A split graph $G=(V,E)$ with partition $(K,I)$.}
    \KwOut{All induced $P_4$ paths with endpoints in increasing order.}
    Construct the sorted lists $S_u\gets N(u)\cap I$ for $u\in K$\;
    Order $K=(u_1,\ldots,u_h)$ by nondecreasing list length\;
    Build the LCE difference index and inverted-list gap pointers\;
    Initialize $M[j]\gets 0$ for $j=1,\ldots,h$\;
    \For{$i=1,\ldots,h$}{
        \ForEach{$x\in S_i$}{
            \ForEach{$j$ in the missing intervals after the run of $i$ in $B_x$}{
                $M[j]\gets i$\;
            }
        }
        \For{$j=i+1,\ldots,h$}{
            \If{$M[j]=i$}{
                $(D_i,D_j)\gets \mathrm{Difference}(u_i,u_j)$\;
                \ForEach{$(a,b)\in D_i\times D_j$}{
                    \eIf{$a<b$}{
                        emit $(a,u_i,u_j,b)$\;
                    }{
                        emit $(b,u_j,u_i,a)$\;
                    }
                }
            }
        }
    }
\end{algorithm}

Here the difference query collects the two exclusive lists $D_i=S_i\setminus S_j$ and $D_j=S_j\setminus S_i$ using the shared iterator, and discards them after streaming their product.

\begin{theorem}[Optimal split-graph listing]\label{thm:p4split}
All induced $P_4$ copies in a split graph can be listed deterministically in $O(m+p_4(G))$ time and $O(m)$ working space.
\end{theorem}
\begin{proof}
The exclusive-difference characterization establishes soundness and completeness.
Every induced $P_4$ determines a unique unordered pair of clique vertices and a unique witness on each side, and Algorithm~\ref{alg:p4split} visits this pair once and emits its unique orientation with increasing endpoints.

The total restricted-list length is $\sum_{u\in K}|S_u|\le m$ since every edge between $K$ and $I$ contributes once.
Sorting the neighborhoods, ordering the clique vertices by cardinality, and constructing the suffix array, LCP array, RMQ structure, inverted lists, and gap pointers therefore take $O(m)$ time and space.
The scan of unordered clique pairs also takes $O(m)$ time since $h(h-1)/2\le m$.
Initializing a gap traversal for every list occurrence costs $O(\sum_{i=1}^h|S_i|)=O(m)$ time in total.
For an incomparable pair $i<j$, put $\alpha=|S_i\setminus S_j|$ and $\beta=|S_j\setminus S_i|$.
Its marking work is $O(\alpha)$, and its difference query takes $O(1+\alpha+\beta)$ time by Lemma~\ref{lem:symmetric-difference-query}.
Because $\alpha,\beta\ge 1$, both costs and the product enumeration are bounded by $O(\alpha\beta)$.
Comparable pairs generate no marks or difference queries.
Summing over all pairs using Equation~(\ref{eq:split-p4-products}) gives $O(m+p_4(G))$ total time.
Only one pair's exclusive lists are retained at a time, so the auxiliary storage is $O(m)$ words.
The time bound matches the input size plus the output size.

If the split partition is not supplied, it can be obtained in $O(m)$ time and space as follows.
Sort the vertices by nonincreasing degree $d_1,\ldots,d_n$, let $s=\max\{i:d_i\ge i-1\}$ and take the first $s$ vertices as $K$ and the rest as $I$.
To see correctness, choose a split partition whose clique has maximum size $\omega$, which is possible by moving an independent vertex adjacent to the whole clique into it if such a vertex exists, since any clique contains at most one vertex of the independent part.
Clique vertices have degree at least $\omega-1$, whereas independent vertices have degree at most $\omega-1$, so $s=\omega$.
Only ties at degree $\omega-1$ can exchange vertices between the two parts.
Any omitted clique vertex of this degree has no neighbors in the independent set, while any included independent vertex of this degree misses exactly one clique vertex.
Thus at most one such swap occurs, and the included independent vertex is adjacent to every remaining clique vertex, while the omitted clique vertex is nonadjacent to every remaining independent vertex.
The resulting partition is valid, and degree counting sort takes $O(m)$ time.
\end{proof}

\section{Listing induced $P_5$ paths}\label{sec:p5general}
An induced $P_5$ is a path $a-x-y-z-b$ on five distinct vertices with edges precisely between consecutive vertices, considered up to reversal.
Let $c_5(G)$ denote the number of uncolored induced $C_5$ copies in $G$.

\begin{theorem}[Main result for $P_5$]\label{thm:p5general}
All uncolored induced $P_5$ copies in a simple, connected, undirected graph $G$ can be listed deterministically in $O(m^2+p_5(G))$ time and $O(m)$ working space.
\end{theorem}

\subsection{The $C_5$ obstruction in middle-path extensions}
For each induced $P_3$ with middle vertex $y$, fix the orientation $x-y-z$ with $x<z$ in the vertex order and define
\[
    A=N(x)\setminus N[y,z],\qquad
    B=N(z)\setminus N[x,y],
\]
where $N[u,v]=N[u]\cup N[v]$.
The sets $A$ and $B$ are disjoint and exclude $x,y,z$.
For every $(a,b)\in A\times B$, the edges $ax,xy,yz,zb$ are present and the pairs $ay,az,xz,xb,yb$ are nonedges.
Consequently, the five vertices induce a $P_5$ if $ab\notin E$ and a $C_5$ if $ab\in E$.
Each induced $P_5$ has a unique middle $P_3$, whereas each induced $C_5$ has five induced $P_3$ subpaths, one centered at each vertex, and each such subpath determines a unique extension pair.
Summing over all induced $P_3$ copies with the fixed orientation yields
\begin{equation}\label{eq:p5-middle-product}
    \sum_{x-y-z}|A|\,|B|=p_5(G)+5c_5(G).
\end{equation}

\paragraph{A worst-case obstruction.}
For an integer $t\ge 1$, replace each vertex of $C_5$ by an independent set of size $t$ and join consecutive parts by complete bipartite graphs.
The resulting graph has $m=5t^2$ edges.
Two vertices in the same part have identical open neighborhoods within every induced subgraph containing both, while the vertices of either $P_5$ or $C_5$ have pairwise distinct open neighborhoods within the respective pattern.
Hence any induced copy of either pattern must use one vertex from each part, which necessarily induces a $C_5$.
It follows that $p_5(G)=0$ and $c_5(G)=t^5$.
By Equation~(\ref{eq:p5-middle-product}), a middle-path algorithm that enumerates every extension pair must reject $5t^5=\Theta(m^{5/2})$ candidates because of the edge $ab$, taking $\Theta(m^{5/2})$ time for these rejections under constant-time adjacency tests.

\subsection{General $P_5$ listing algorithm}\label{sec:p5residual}
For each oriented terminal edge $(a,x)$ with $ax\in E$, define the residual induced subgraph
\begin{equation}\label{eq:p5-residual}
    H_{ax}=G\bigl[(V\setminus N[a])\cup\{x\}\bigr].
\end{equation}
Algorithm~\ref{alg:p5general} applies Algorithm~\ref{alg:p4end} to each residual graph with root $x$ and tests the order of the two endpoints.

\begin{algorithm}[H]
    \DontPrintSemicolon
    \SetAlgoLongEnd
    \caption{General-$P_5$-Listing}\label{alg:p5general}
    \KwIn{A simple, connected, undirected graph $G=(V,E)$.}
    \KwOut{All induced $P_5$ paths with endpoints in increasing order.}
    Sort the adjacency lists\;
    \ForEach{oriented edge $(a,x)$ with $ax\in E$}{
        Construct $H_{ax}\gets G[(V\setminus N[a])\cup\{x\}]$\;
        \ForEach{$(x,y,z,b)$ yielded by \textup{\textsc{Endpoint-Rooted-$P_4$}}$(H_{ax},x)$}{
            \If{$a<b$}{
                emit $(a,x,y,z,b)$\;
            }
        }
        Discard $H_{ax}$ and its local index\;
    }
\end{algorithm}

\begin{lemma}[Residual-path correspondence]\label{lem:p5-residual}
For an oriented edge $(a,x)$, the induced $P_4$ paths $x-y-z-b$ in $H_{ax}$ rooted at endpoint $x$ are in bijection with induced $P_5$ paths $a-x-y-z-b$ in $G$ having oriented terminal edge $(a,x)$.
\end{lemma}
\begin{proof}
Let $x-y-z-b$ be an induced $P_4$ in $H_{ax}$.
Since $H_{ax}$ is an induced subgraph of $G$, the edges $xy,yz,zb$ and the nonedges $xz,xb,yb$ hold in $G$.
The chosen edge $ax$ is present, and $y,z,b\in V\setminus N[a]$ are distinct from $a$ and nonadjacent to $a$.
Thus the five vertices are distinct and induce exactly the four edges $ax,xy,yz,zb$.
Conversely, for any induced $P_5$ ordered as $a-x-y-z-b$, the vertices $y,z,b$ lie outside $N[a]$, so its suffix is an induced $P_4$ rooted at $x$ in $H_{ax}$.
Prepending $a$ and deleting $a$ are inverse operations on these two families of paths.
\end{proof}

\paragraph{Canonical generation.}
By Lemmas~\ref{lem:p4end} and~\ref{lem:p5-residual}, each induced copy $a-x-y-z-b$ is encountered exactly once at $(a,x)$ and exactly once at $(b,z)$, in opposite orientations.
These are its only oriented terminal edges, so the test $a<b$ in Algorithm~\ref{alg:p5general} retains precisely one encounter and emits the canonical orientation.

\begin{proof}[Proof of Theorem~\ref{thm:p5general}]
Sort the adjacency lists in $O(m)$ time and space.
For each of the $2m$ oriented edges $(a,x)$, mark $N[a]\setminus\{x\}$ and scan the vertices and edges to construct $H_{ax}$ with compact local identifiers in $O(m)$ time.
Since $H_{ax}$ has $O(m)$ vertices and edges, Algorithm~\ref{alg:p4end} constructs its restricted lists, suffix array, LCP array, and RMQ structure in $O(m)$ time and space.
Let $q_{ax}$ count the induced $P_4$ copies in $H_{ax}$ having $x$ as an endpoint.
By Lemma~\ref{lem:p4end}, each rooted invocation takes $O(m+q_{ax})$ time, including $O(m)$ non-output overhead.
Mapping back to host identifiers, extending the suffix, and testing the endpoint order take $O(1)$ time per suffix.
By Lemma~\ref{lem:p5-residual}, each induced $P_5$ contributes exactly two rooted suffixes, so
\[
    \sum_{(a,x):\,ax\in E}q_{ax}=2p_5(G),
\]
where the sum ranges over both orientations of each edge.
The total running time is therefore
\[
    O(m)+\sum_{(a,x):\,ax\in E}O(m+q_{ax})
    =O(m^2+p_5(G)).
\]
Only one residual graph and its local index are retained at a time, and outputs are streamed, yielding $O(m)$ working space.
\end{proof}

\subsection{Subquadratic listing in bipartite and triangle-free graphs}\label{sec:p5special}
For a vertex $v$, write $d(v)=|N(v)|$, and let $\kappa$ be the degeneracy of $G$, defined as the maximum minimum degree of its nonempty induced subgraphs.
Triangle-freeness allows all terminal edges incident to a prescribed second vertex $x$ to be processed together, while bipartiteness additionally rules out an edge between the endpoints of a five-vertex path candidate.

\begin{theorem}[Subquadratic $P_5$ listing]\label{thm:p5special}
All uncolored induced $P_5$ copies can be listed deterministically using $O(m)$ working space within the following time bounds.
\begin{enumerate}
    \item In bipartite graphs, $O(m^{3/2}+p_5(G))$.
    \item In triangle-free graphs of degeneracy $\kappa$, $O(m^{3/2}\sqrt{\kappa+1}+p_5(G))$, and hence $O(m^{7/4}+p_5(G))$.
\end{enumerate}
\end{theorem}

\begin{lemma}[Rooted listing in triangle-free graphs]\label{lem:p5-tf-rooted}
Let $G$ be triangle-free and let $x\in V$ be prescribed.
If $q_x$ counts the induced $P_5$ copies in which $x$ is the second or fourth vertex, these copies can be listed in $O(m+q_x)$ time and $O(m)$ working space after the initial neighborhood preprocessing.
\end{lemma}
\begin{proof}
Orient each requested path as $a-x-y-z-b$, and for each $u\in V$ let $C_u=N(x)\cap N(u)$.
Traversing the sorted list $N(x)$ and appending each $w\in N(x)$ to $C_u$ for every $u\in N(w)$ constructs sorted common-neighborhood lists in $O(m)$ time and space, since
\[
    \sum_{u\in V}|C_u|=\sum_{w\in N(x)}d(w)\le 2m.
\]
Store the positions of the entries of $C_u$ in $N(x)$ and represent $F_u=N(x)\setminus N(u)$ by the nonempty complementary intervals in that array.
There are at most $|C_u|+1$ such intervals, so their construction and storage also cost $O(m)$, and each $F_u$ can be enumerated in $O(1+|F_u|)$ time.

For each oriented edge $(z,b)$ with $z,b\notin N[x]$, put
\[
    C=C_z,\qquad A=N(x)\setminus\bigl(N(z)\cup N(b)\bigr).
\]
Since $zb\in E$ and $G$ is triangle-free, $N(z)\cap N(b)=\emptyset$, so $C_z\cap C_b=\emptyset$ and
\[
    |A|=d(x)-|C_z|-|C_b|,\qquad F_b=A\cup C_z.
\]
Every pair $(a,y)\in A\times C$ determines an induced $P_5$ $a-x-y-z-b$.
Indeed, the four path edges follow from the definitions, the nonedges $xz,xb,az,ab$ follow from the query restriction and $A$, and $ay,yb$ are nonedges since each pair consists of neighbors of a common vertex in a triangle-free graph.
The two factors are disjoint and contained in $N(x)$, while $z,b$ lie outside $N[x]$.
Conversely, each requested path has a unique orientation with $x$ second, and its last edge and vertices $a,y$ determine exactly one such pair.

Test the two factor cardinalities in constant time and skip empty products.
For each nonempty product, enumerate $F_b$, use membership marks for $N(z)$ to identify its elements in $A$, and report every pair in $A\times C$.
The scan costs $O(1+|A|+|C|)=O(|A||C|)$ because both factors are nonempty.
Process the oriented edges in groups with common first vertex $z$, marking $N(z)$ once per group and marking $N[x]$ once for the invocation.
The edge scans and all neighborhood marking take $O(m)$ time, and the nonempty products sum to $q_x$.
\end{proof}

\paragraph{Paths with low-degree second and fourth vertices.}
For an integer threshold $D\ge 1$, let $L_D=\{v\in V:d(v)\le D\}$ and $H_D=V\setminus L_D$.
Let $p_5^{LL}$ count the induced $P_5$ copies whose second and fourth vertices both belong to $L_D$.

\begin{lemma}[Low-degree listing]\label{lem:p5-low}
The copies counted by $p_5^{LL}$ can be listed in triangle-free graphs in $O(mD(\kappa+1)+p_5^{LL})$ time and $O(m)$ working space.
In bipartite graphs the running time is $O(mD+p_5^{LL})$.
\end{lemma}
\begin{proof}
For each possible middle vertex $y\in V$ and prospective endpoint $a\notin N[y]$, define $S_{y,a}=N(y)\cap N(a)\cap L_D$, retaining only nonempty sets.
Write $M_y=\sum_a|S_{y,a}|$ and $M=\sum_y M_y$.
Each membership corresponds to an ordered wedge $y-x-a$ centered at a low-degree vertex $x$, and therefore
\[
    M\le\sum_{x\in L_D}d(x)(d(x)-1)\le 2mD,\qquad
    M_y\le\sum_{x\in N(y)\cap L_D}d(x)\le 2m.
\]

Fix $y$ and abbreviate $S_{y,a}$ to $S_a$.
For distinct endpoints $a,b$ with $ab\notin E$, the paths $a-x-y-z-b$ under consideration are precisely the pairs in
\[
    (S_a\setminus S_b)\times(S_b\setminus S_a).
\]
The exclusive differences exclude $xb$ and $az$, the endpoint domains exclude $ay$ and $by$, and triangle-freeness excludes $xz$ because $x,z\in N(y)$.
Together with $ab\notin E$ and the disjointness of the factors, this proves the characterization.

Rank the $r_y$ nonempty sets by nondecreasing size, breaking ties by endpoint identifier, and write $S_i=S_{y,a_i}$ for the set of rank $i$.
Apply the inverted-list gap pointers of Section~\ref{sec:p4split} to enumerate exactly the witnesses $(i,j,x)$ with $i<j$ and $x\in S_i\setminus S_j$.
Each witness certifies that both exclusive differences are nonempty by the size ordering.
For each $i$, process an encountered $j$ only on its first witness, using timestamps.
Reject adjacent endpoint pairs before querying the LCE difference index, and otherwise report the product of the two differences.
For an accepted pair, put $\alpha=|S_i\setminus S_j|$ and $\beta=|S_j\setminus S_i|$.
Its $\alpha$ witnesses, $O(1+\alpha+\beta)$ difference-query cost, and product enumeration take $O(\alpha\beta)$ time since $\alpha,\beta\ge 1$.
Each requested path determines a unique middle vertex, unordered endpoint pair, and exclusive-difference pair, so it is emitted exactly once.
Reverse the tuple when necessary to order its endpoints increasingly.

\paragraph{Adjacent endpoint pairs.}
In a bipartite graph, every prospective endpoint $a$ is in the same bipartition class as $y$, since they share a neighbor.
Thus all prospective endpoint pairs are nonadjacent, and all witness work is charged to valid outputs.
For triangle-free graphs, orient the host edges according to a degeneracy ordering, from earlier to later vertices, giving maximum outdegree at most $\kappa$.
Such an ordering can be constructed in $O(m)$ time by repeatedly deleting a minimum-degree vertex using degree buckets.
For fixed $y$, mark the $r_y$ prospective endpoints and scan their outgoing edges to construct the graph induced by these endpoints in $O((\kappa+1)r_y)$ time.
Mark the neighbors of $a_i$ in this local graph once before generating witnesses for rank $i$, using a separate timestamp array, so each endpoint-adjacency test takes constant time and all marking costs are bounded by the local construction cost.
Writing $s_{y,a}=|S_{y,a}|$ (zero for omitted sets), the total number $W$ of witnesses belonging to adjacent endpoint pairs satisfies
\[
    W\le\sum_y\sum_{ab\in E}\min(s_{y,a},s_{y,b})
    \le\sum_y\sum_{a\to b}s_{y,a}\le\kappa M.
\]

\paragraph{Local construction and space.}
Process one middle vertex $y$ at a time, traversing $x\in N(y)\cap L_D$ in increasing order and appending $x$ to $S_{y,a}$ for each $a\in N(x)\setminus\{y\}$.
Triangle-freeness ensures $a\notin N[y]$, and the traversal constructs sorted sets.
Compact the identifiers of the internal vertices occurring in the lists, bucket-sort the nonempty sets by cardinality, and build their LCE index and inverted-list gap pointers in $O(d(y)+M_y)$ time and space.
Vertex-indexed auxiliary arrays are initialized once and reset at touched entries.
The base construction and witness initialization costs sum to $O(m+M)$, since $\sum_y d(y)=2m$.
In triangle-free graphs, local endpoint graphs cost $O((\kappa+1)M)$ in total because $r_y\le M_y$, and the rejected witnesses cost $O(\kappa M)$.
Bipartite graphs require only the base construction and the successful witness work.
Using $M\le 2mD$ proves the two time bounds.
By $M_y\le 2m$, the lists and indexes for one middle vertex, its local endpoint graph with at most $m$ edges, and one pair of exclusive differences occupy $O(m)$ working space.
\end{proof}

\begin{proof}[Proof of Theorem~\ref{thm:p5special}]
Sort the adjacency lists once in $O(m)$ time and fix an integer $D\ge 1$.
Use Lemma~\ref{lem:p5-low} for the paths with both designated internal vertices in $L_D$.
For each $x\in H_D$, invoke Lemma~\ref{lem:p5-tf-rooted}, retaining a generated path $a-x-y-z-b$ precisely when $z\in L_D$ or $x<z$.
Every remaining copy has at least one high-degree vertex in its second and fourth positions, and the rule selects exactly one rooted orientation even when both are high-degree.
Reverse the retained tuple when necessary to put its endpoints in increasing order.
As $|H_D|\le 2m/D$ and $\sum_{x\in H_D}q_x\le 2p_5(G)$, all rooted calls together take $O(m^2/D+p_5(G))$ time.

In bipartite graphs, the combined time is $O(mD+m^2/D+p_5(G))$.
Choosing $D=\lceil\sqrt m\rceil$ gives the claimed $O(m^{3/2}+p_5(G))$ bound.
In triangle-free graphs, the combined time is
\[
    O\left(mD(\kappa+1)+\frac{m^2}{D}+p_5(G)\right).
\]
Choosing $D=\lceil\sqrt{m/(\kappa+1)}\rceil$ balances the two overhead terms up to constant factors, since $\kappa+1\le n\le 2m$.
The time is consequently $O(m^{3/2}\sqrt{\kappa+1}+p_5(G))$.
A subgraph of minimum degree $\kappa$ contains at least $\kappa+1$ vertices, so $m\ge\kappa(\kappa+1)/2$ and $\kappa=O(\sqrt m)$, yielding the bound $O(m^{7/4}+p_5(G))$.
All local structures are discarded after each middle vertex or rooted invocation, and the output is streamed, giving $O(m)$ working space.
\end{proof}

\section{Listing longer induced paths}\label{sec:longer-paths}
\subsection{Listing longer odd induced paths}\label{sec:odd}
Fix an integer $k\ge 2$ and write an oriented induced $P_{2k+1}$ as
\[
    (a_1,x_1,a_2,x_2,\ldots,a_k,x_k,b),
\]
where all $2k+1$ vertices are distinct and two vertices are adjacent if and only if they are consecutive in the tuple.
We extend the terminal-edge algorithm of Section~\ref{sec:p5residual} by fixing the first $2k-2$ vertices and listing a rooted four-vertex suffix that shares the final prefix vertex.

\begin{theorem}[Odd induced path listing]\label{thm:odd}
For every fixed integer $k\ge 2$, all uncolored induced $P_{2k+1}$ copies in a simple, connected, undirected graph $G$ can be listed deterministically in $O_k(m^k+p_{2k+1}(G))$ time and $O_k(m)$ working space.
\end{theorem}

\subsubsection{Disjoint edge prefixes and residual graphs}
Let $\vec E=\{(u,v):uv\in E\}$ be the set of both orientations of the host edges.
Enumerate ordered tuples
\[
    M=((a_1,x_1),\ldots,(a_{k-1},x_{k-1}))\in\vec E^{\,k-1},
\]
and associate each tuple with the candidate prefix $\pi_M=(a_1,x_1,\ldots,a_{k-1},x_{k-1})$.
Call $M$ valid if its selected edges are pairwise vertex-disjoint and the subgraph induced by the vertices of $\pi_M$ has edge set precisely
\[
    \{a_ix_i:1\le i\le k-1\}\cup\{x_i a_{i+1}:1\le i\le k-2\}.
\]
Thus a valid tuple specifies an oriented induced $P_{2k-2}$, including the connecting edges between successive selected edges.
The tuple order and individual edge orientations specify the prefix positions uniquely, and there are $(2m)^{k-1}$ candidates in total.

For a valid $M$, let $r_M=x_{k-1}$ and let $W_M$ be the set of the first $2k-3$ vertices of $\pi_M$.
Define the residual induced subgraph
\begin{equation}\label{eq:odd-residual}
    H_M=G[V_M],\qquad
    V_M=\{r_M\}\cup\left(V\setminus\bigcup_{v\in W_M}N[v]\right).
\end{equation}
Each vertex in $V_M\setminus\{r_M\}$ is distinct from and nonadjacent to every vertex in $W_M$.
Apply Algorithm~\ref{alg:p4end} to $H_M$ with root $r_M$ and extend the prefix by the last three vertices of each rooted suffix.

\begin{algorithm}[H]
    \DontPrintSemicolon
    \SetAlgoLongEnd
    \caption{General-$P_{2k+1}$-Listing$(G,k)$}\label{alg:odd}
    \KwIn{A simple, connected, undirected graph $G=(V,E)$ and a fixed integer $k\ge 2$.}
    \KwOut{All induced $P_{2k+1}$ paths with endpoints in increasing order.}
    Sort the adjacency lists\;
    \ForEach{ordered edge tuple $M\in\vec E^{\,k-1}$}{
        \If{$M$ specifies a valid induced prefix $\pi_M$}{
            Construct $H_M$ as in Equation~(\ref{eq:odd-residual})\;
            \ForEach{$(r_M,a_k,x_k,b)$ yielded by \textup{\textsc{Endpoint-Rooted-$P_4$}}$(H_M,r_M)$}{
                \If{$a_1<b$}{
                    emit $(\pi_M,a_k,x_k,b)$\;
                }
            }
            Discard $H_M$ and its local index\;
        }
    }
\end{algorithm}

\subsubsection{Correctness and complexity}
\begin{proof}[Correctness of Algorithm~\ref{alg:odd}]
Fix a valid $M$.
The rooted suffix $(r_M,a_k,x_k,b)$ is an induced $P_4$ in $H_M$ and hence in $G$.
By Equation~(\ref{eq:odd-residual}), its last three vertices avoid all closed neighborhoods of the earlier prefix vertices.
Consequently, concatenating $\pi_M$ with $(a_k,x_k,b)$ gives $2k+1$ distinct vertices with exactly the edges of the prefix and the suffix, and no other edges.
Thus every generated tuple induces a $P_{2k+1}$.

Conversely, every orientation of an induced $P_{2k+1}$ determines a unique valid tuple $M$ by selecting the edges in its first $2k-2$ positions in the prescribed pairs.
Its last three vertices lie in $V_M\setminus\{r_M\}$ by inducedness, so the corresponding rooted suffix is returned exactly once by Lemma~\ref{lem:p4end}.
Since each ordered tuple $M$ is visited once and the rooted suffix is unique, each oriented induced path is generated exactly once.
An uncolored copy has exactly two orientations, and precisely one satisfies $a_1<b$, proving that the algorithm emits each copy in its canonical orientation exactly once.
\end{proof}

\begin{proof}[Proof of Theorem~\ref{thm:odd}]
As in the $P_5$ algorithm, sort the adjacency lists in $O(m)$ time.
Iterating over the Cartesian power $\vec E^{\,k-1}$ by nested edge scans requires $O_k(1)$ time per candidate and $O(k)$ words for the current tuple.

For each candidate, check distinctness of its $2k-2$ identifiers, mark their prefix positions, and scan their adjacency lists to verify the prescribed edges and nonedges.
This costs $O_k(m)$ time using a reusable vertex-indexed array.
For a valid prefix, mark $\bigcup_{v\in W_M}N[v]$, retain $r_M$, and construct $H_M$ with compact local identifiers by scanning the vertices and edges.
These operations take $O_k(m)$ time and space.
Since $H_M$ has $O(m)$ vertices and edges, its local LCE structures take $O(m)$ time and space to construct.

Let $q_M$ count the rooted suffixes returned for $M$, with $q_M=0$ for invalid tuples.
By Lemma~\ref{lem:p4end}, the total cost for each candidate, including prefix verification, residual construction, rooted listing, identifier recovery, and the endpoint-order test, is $O_k(m+q_M)$.
The correctness argument gives
\[
    \sum_{M\in\vec E^{\,k-1}}q_M=2p_{2k+1}(G).
\]
Summing over the candidates, the total running time is
\[
    O(m)+O_k\bigl((2m)^{k-1}m+2p_{2k+1}(G)\bigr)
    =O_k(m^k+p_{2k+1}(G)).
\]
Only the current edge tuple, the input graph, reusable marking arrays, one residual graph and its local index are stored.
Each path is streamed in $O(k)$ time, so the working space is $O_k(m)$.
\end{proof}

\paragraph{The case of $P_7$.}
For $k=3$, the prefix consists of $(a_1,x_1,a_2,x_2)$, and the residual graph retains $x_2$ while deleting the other vertices in $N[a_1]\cup N[x_1]\cup N[a_2]$.
Each rooted suffix $(x_2,a_3,x_3,b)$ extends this prefix to a seven-vertex induced path.
The $(2m)^2$ ordered edge-pair candidates and $O(m)$ overhead per candidate give $O(m^3+p_7(G))$ time and $O(m)$ working space.

\subsection{Listing arbitrary even induced paths}\label{sec:even}
Fix $k\ge 2$, let $\ell=2k$, and represent an oriented induced $P_{2k}$ by $P=(v_1,\ldots,v_\ell)$, where the vertices are distinct and $v_iv_j\in E$ if and only if $|i-j|=1$.
The prefix reduction fixes the first $\ell-3$ vertices and completes them with a rooted $P_4$ sharing $v_{\ell-3}$.
A degree split improves this bound by treating high-degree vertices in the four-vertex suffix through rooted queries and enumerating low-degree suffixes directly.

\begin{theorem}[Even induced path listing]\label{thm:even}
For every fixed integer $k\ge 2$, all uncolored induced $P_{2k}$ copies can be listed deterministically in
\[
    O_k\left(\min\{nm^{k-1},m^{k-1/3}\}+p_{2k}(G)\right)
\]
time and $O_k(m)$ working space.
\end{theorem}

\subsubsection{Odd-prefix reduction}
Choose $k-2$ ordered oriented edges for positions $(1,2),(3,4),\ldots,(\ell-5,\ell-4)$ and a vertex $t$ for position $\ell-3$.
For $k=2$ the edge tuple is empty and the prefix consists of $t$ alone.
Reject candidates with repeated vertices or incorrect prefix adjacencies.
For each valid prefix with vertex set $A$, construct
\[
    G\left[\{t\}\cup\left(V\setminus\bigcup_{a\in A\setminus\{t\}}N[a]\right)\right]
\]
and invoke the endpoint-rooted $P_4$ routine at $t$.
The argument of Section~\ref{sec:odd} gives a bijection between rooted suffixes and induced extensions of this prefix.
Every oriented path determines exactly one prefix and one suffix, so retaining only $v_1<v_\ell$ emits each copy once.
There are $n(2m)^{k-2}$ candidates, each with $O_k(m)$ non-output cost by the prefix verification and residual-index construction used for odd paths.
Including the initial preprocessing, the total time is $O_k(nm^{k-1}+p_{2k}(G))$, with $O_k(m)$ working space.

\subsubsection{Rooted completion at an arbitrary position}
\begin{lemma}[Even paths with a prescribed root position]\label{lem:even-root}
After the initial neighborhood preprocessing, for a specified $r\in V$ and position $j\in\{1,\ldots,\ell\}$, all oriented induced $P_{2k}$ paths with $v_j=r$ can be listed exactly once in $O_k(m^{k-1}+q_{r,j})$ time and $O_k(m)$ working space, where $q_{r,j}$ counts these oriented paths.
\end{lemma}
\begin{proof}
Fix $v_j=r$ and assign the other predetermined positions using $k-2$ oriented edges.
The following two cases, together with their reversals under $i\mapsto\ell+1-i$, cover every position $j$.

\paragraph{Odd $j\le\ell-3$.}
Anchor positions $1,\ldots,\ell-3$, leaving the final three positions unassigned.
Removing position $j$ divides the anchor interval into two even-sized intervals, of sizes $j-1$ and $\ell-3-j$, which are covered by pairing consecutive positions.
Verify the induced prefix and apply the odd-prefix reduction with root $t=v_{\ell-3}$.

\paragraph{$j=2$.}
Anchor $v_2=r$ and positions $5,\ldots,\ell$, pairing consecutive positions of the latter interval.
Let $A$ be the set of anchor images and verify every required adjacency and nonadjacency among them.
The common domain for $v_1$ and $v_3$ is
\[
    Y=(N(r)\setminus A)\setminus\bigcup_{a\in A\setminus\{r\}}N(a).
\]
Let $R$ consist of vertices in $V\setminus A$ that are nonadjacent to $r$, adjacent to $v_5$ if $\ell\ge 6$, and nonadjacent to every anchor in positions $6,\ldots,\ell$.
Run the internal-rooted $P_4$ routine on $G[\{r\}\cup Y\cup R]$ at $r$, assigning its oriented outputs to positions $(1,2,3,4)$.
Indeed, $Y\subseteq N(r)$ and $R\subseteq V\setminus N[r]$, so these are exactly the root's neighborhood and non-neighborhood in the residual graph.
Their definitions impose all conditions between the new vertices and the suffix anchors, while the rooted routine checks the relations within the four-vertex path.

The reflected cases cover even $j\ge 4$ and $j=\ell-1$, respectively.
In each case the assigned vertices are checked for distinctness and their exact adjacency pattern, and the residual domains exclude every other anchor image.
Thus each rooted output is a valid induced extension, and every oriented path with $v_j=r$ determines a unique assignment of the prescribed edges and a unique rooted completion.
The fixed number of anchor neighborhoods can be scanned to verify the assignments and construct the residual domains in $O_k(m)$ time.
By Lemmas~\ref{lem:p4end} and~\ref{lem:p4int}, each of the $(2m)^{k-2}$ candidates takes $O_k(m)$ time plus its output cost, proving the time bound.
Only one candidate and its residual graph and index are stored at a time.
\end{proof}

\subsubsection{Degree-split enumeration}
Set $D=\lceil m^{1/3}\rceil$ and partition $V$ by vertex degrees in $G$:
\[
    H=\{v\in V:d(v)>D\},\qquad L=V\setminus H.
\]
Then $|H|\le 2m/D$.
Write $S(P)=\{v_{\ell-3},v_{\ell-2},v_{\ell-1},v_\ell\}$ for the four-vertex suffix of an oriented path $P$.

\paragraph{Suffixes containing a high-degree vertex.}
For each $r\in H$ and each position $j\in\{\ell-3,\ldots,\ell\}$, apply Lemma~\ref{lem:even-root}.
Retain a generated path $P$ exactly when $v_1<v_\ell$ and $r=\min(H\cap S(P))$.
Every canonically oriented path with a high-degree suffix vertex passes these tests in exactly one query, because its smallest high-degree suffix vertex occupies a unique position.
Each oriented path is encountered in at most four queries, so the total cost of this phase is
\[
    O_k(|H|m^{k-1}+p_{2k}(G))
    =O_k(m^k/D+p_{2k}(G)).
\]

\paragraph{All-low-degree suffixes.}
Assign the first $\ell-4$ positions using $k-2$ ordered oriented edges, verifying that they form an induced prefix with vertex set $B$.
If $B\ne\emptyset$, put $t=v_{\ell-4}$ and define the allowed domains
\[
    U=(N(t)\setminus B)\setminus\bigcup_{a\in B\setminus\{t\}}N(a),
    \qquad W=V\setminus\bigcup_{a\in B}N[a].
\]
For an empty prefix set $U=W=V$.
The first suffix vertex must belong to $U\cap L$, and its other three vertices to $W\cap L$.
These domains enforce exactly the required edges and nonedges between the prefix and suffix.

Enumerate each oriented edge $(s,y)$ with $s\in U\cap L$ and $y\in W\cap L$.
Mark $N[s]$ and enumerate $z\in(N(y)\cap W\cap L)\setminus N[s]$.
For each such $z$, use a separate timestamp array to mark $N[s]\cup N[y]$ and enumerate $b\in(N(z)\cap W\cap L)\setminus(N[s]\cup N[y])$.
The three consecutive edges, the closed-neighborhood exclusions, and simplicity of $G$ imply that $(s,y,z,b)$ is an induced $P_4$ on distinct vertices.
By the domain restrictions it extends the fixed prefix to an induced $P_{2k}$, and conversely every valid low-degree suffix is reached once by these loops.
Emit the completed path only if its first endpoint is smaller than its last endpoint.

For each prefix candidate its verification and domain construction take $O_k(m)$ time.
There are at most $2m$ initial suffix edges, at most $D$ choices for $z$ per edge, and $O(D)$ marking and scanning work per triple $(s,y,z)$.
All membership tests use constant-time marks, and the separate arrays preserve the outer neighborhood marks during each inner scan.
Thus the time per prefix candidate is $O_k(mD^2)$, and over the $(2m)^{k-2}$ candidates the low-degree suffix phase costs $O_k(m^{k-1}D^2)$ time.
Processing one prefix at a time gives $O_k(m)$ working space.

Algorithm~\ref{alg:even} combines the odd-prefix reduction and the degree-split enumeration.

\begin{algorithm}[tbp]
    \DontPrintSemicolon
    \SetAlgoLongEnd
    \caption{General-$P_{2k}$-Listing$(G,k)$}\label{alg:even}
    \KwIn{A simple, connected, undirected graph $G=(V,E)$ and fixed $k\ge 2$.}
    \KwOut{All induced $P_{2k}$ paths with endpoints in increasing order.}
    Sort the adjacency lists\;
    $D\gets\lceil m^{1/3}\rceil$\;
    \If{$n\le D^2$}{
        List using the odd-prefix reduction\;
        \Return\;
    }
    Construct $H$ and $L$ using threshold $D$\;
    \ForEach{$r\in H$ and $j\in\{\ell-3,\ldots,\ell\}$}{
        \ForEach{oriented path $P$ yielded by Lemma~\ref{lem:even-root} for $(r,j)$}{
            \If{$v_1<v_\ell$ and $r=\min(H\cap S(P))$}{emit $P$\;}
        }
    }
    \ForEach{ordered edge tuple $M\in\vec E^{\,k-2}$}{
        \If{$M$ does not specify a valid prefix $\rho$}{continue\;}
        Construct the domains $U,W$ of $\rho$\;
        \ForEach{oriented edge $(s,y)$ with $s\in U\cap L$, $y\in W\cap L$}{
            Mark $N[s]$\;
            \ForEach{$z\in(N(y)\cap W\cap L)\setminus N[s]$}{
                Mark $N[s]\cup N[y]$ in a second array\;
                \ForEach{$b\in(N(z)\cap W\cap L)\setminus(N[s]\cup N[y])$}{
                    $P\gets(\rho,s,y,z,b)$\;
                    \If{$v_1<v_\ell$}{emit $P$\;}
                }
            }
        }
    }
\end{algorithm}

\begin{proof}[Proof of Theorem~\ref{thm:even}]
Each induced copy has a unique orientation with $v_1<v_\ell$.
Its four-vertex suffix either contains a high-degree vertex, in which case the minimum-root rule selects exactly one rooted query, or consists entirely of low-degree vertices, in which case its unique prefix and suffix are enumerated in the low-degree phase.
The degree-split algorithm therefore emits every copy exactly once.
Including shared preprocessing, its time is
\[
    O_k\left(\frac{m^k}{D}+m^{k-1}D^2+p_{2k}(G)\right)
    =O_k(m^{k-1/3}+p_{2k}(G)).
\]
Since $D^2=\Theta(m^{2/3})$, the comparison $n\le D^2$ selects the smaller of this overhead and the odd-prefix overhead $nm^{k-1}$ up to constant factors.
All local queries and prefixes are processed sequentially and their output is streamed, giving the stated working-space bound.
\end{proof}

\paragraph{A sharper degree threshold.}
Lemma~\ref{lem:even-root} also permits a split according to degrees in the entire path.
Use all $\ell$ root positions in the high-degree phase and retain only the canonical orientation whose root is the minimum high-degree vertex of the path.
For paths containing only low-degree vertices, begin with an oriented low-degree edge and recursively extend induced prefixes, marking the closed neighborhoods of all prefix vertices except the last and marking the last vertex itself.
Scanning the last vertex's neighborhood and retaining unmarked low-degree vertices implements precisely the induced extensions in $O_k(D)$ time per incomplete prefix.
Save its extension list before recursing, so the marking array can be reused at the next level.
There are at most $2mD^{s-2}$ oriented prefixes on $s$ vertices, so the work over $2\le s\le 2k-1$ is $O_k(mD^{2k-2})$.
Emit each completed path only if $v_1<v_\ell$.
At most $2k$ extension lists of size at most $D$ are stored simultaneously.
The high-degree cost remains $O_k(m^k/D+p_{2k}(G))$.
Choosing $D=\lceil m^{(k-1)/(2k-1)}\rceil$ balances these terms and, in combination with the odd-prefix reduction, yields the stronger bound
\[
    O_k\left(\min\{nm^{k-1},m^{k-(k-1)/(2k-1)}\}+p_{2k}(G)\right)
\]
with $O_k(m)$ working space.

\paragraph{The case of $P_6$.}
For $k=3$, the odd prefix has three vertices and is covered by one oriented edge and one vertex.
Theorem~\ref{thm:even} gives $O(\min\{nm^2,m^{8/3}\}+p_6(G))$ time and $O(m)$ working space.
The sharper threshold $D=\lceil m^{2/5}\rceil$ improves the second overhead term to $m^{13/5}$.

\section{Theoretical synthesis and open research questions}\label{sec:synthesis}
\subsection{Summary of results and optimality}
LCE-based symmetric-difference reporting charges neighborhood comparisons to witnesses, while induced prefixes reduce longer-path listing to rooted $P_4$ instances.
Degree decompositions and incomparable-neighborhood products further reduce the overhead when the pattern or host structure permits them.

Table~\ref{tab:path-listing-bounds} summarizes the deterministic bounds of Theorems~\ref{thm:p3}, \ref{thm:p4}, \ref{thm:p4split}, \ref{thm:p5general}, \ref{thm:p5special}, \ref{thm:odd}, and~\ref{thm:even}, including the sharper even-path bound of Section~\ref{sec:even}.
All host graphs are connected.
Write $p_j=p_j(G)$, let $q$ count the copies satisfying the prescribed $P_4$ root role, and fix $k$.

\begin{table}[!htbp]
    \centering
    \small
    \setlength{\tabcolsep}{3pt}
    \renewcommand{\arraystretch}{1.2}
    \begin{tabular}{@{}p{0.25\textwidth}p{0.55\textwidth}p{0.16\textwidth}@{}}
        \hline
        Pattern and host & Total running time & Working space\\
        \hline
        $P_3$, general$^{\dagger}$ & $O(m+p_3)$ & $O(m)$\\
        $P_4$, general & $O(\min\{nm,m^{5/3}\}+p_4)$ & $O(m)$\\
        $P_4$, either root role$^{\dagger}$ & $O(m+q)$ & $O(m)$\\
        $P_4$, split$^{\dagger}$ & $O(m+p_4)$ & $O(m)$\\
        $P_5$, general & $O(m^2+p_5)$ & $O(m)$\\
        $P_5$, bipartite & $O(m^{3/2}+p_5)$ & $O(m)$\\
        $P_5$, triangle-free & $O(m^{3/2}\sqrt{\kappa+1}+p_5)$ & $O(m)$\\
        $P_{2k+1}$, general & $O_k(m^k+p_{2k+1})$ & $O_k(m)$\\
        $P_{2k}$, general & $O_k(\min\{nm^{k-1},m^{k-(k-1)/(2k-1)}\}+p_{2k})$ & $O_k(m)$\\
        \hline
    \end{tabular}
    \caption{Deterministic induced-path listing bounds, including input preprocessing.
    A dagger ($\dagger$) denotes input-plus-output optimal time.}
    \label{tab:path-listing-bounds}
\end{table}

For a fixed $j$, the adjacency-list input occupies $\Theta(n+m)=\Theta(m)$ words and writing all induced $P_j$ copies requires $\Omega(p_j(G))$ time.
Under the explicit input-reading and output-writing convention of the computational model, the resulting worst-case input-plus-output lower bound is
\[
    \Omega(m+p_j(G)).
\]
The $P_3$ and split-graph $P_4$ algorithms attain this bound, and each rooted $P_4$ algorithm attains the corresponding bound $\Omega(m+q)$ including preprocessing.
These algorithms are asymptotically time-optimal in this measure.
The remaining entries of Table~\ref{tab:path-listing-bounds} give upper bounds on the achievable overhead, with the triangle-free $P_5$ bound specializing to $O(m^{7/4}+p_5(G))$ since $\kappa=O(\sqrt m)$.
Determining the optimal overhead for those general and restricted listing problems remains a direction for further analysis.

\subsection{Open research questions}
\begin{enumerate}
    \item \textbf{Optimal unrooted $P_4$ listing.}
    Does there exist a deterministic algorithm that lists all induced $P_4$ copies in arbitrary connected graphs in $O(m+p_4(G))$ time?
    The general bound has overhead $\min\{nm,m^{5/3}\}$, and the rooted and split-host algorithms attain input-plus-output time for their respective listing problems.

    \item \textbf{Subquadratic general $P_5$ listing.}
    Can all induced $P_5$ copies in arbitrary connected graphs be listed deterministically in $O(m^{2-\varepsilon}+p_5(G))$ time for some constant $0<\varepsilon<1$?
    The bipartite and triangle-free results exploit structural exclusions of chords and provide concrete cases in which such an improvement is possible.

    \item \textbf{Amortized indexing across residual graphs.}
    Can a shared LCE-based difference index support the neighborhood families arising in the residual graphs $H_{ax}$ of Equation~(\ref{eq:p5-residual}) with total construction and update time $o(m^2)$ over the $2m$ oriented edges, $O(m)$ working space, and $O(1+|A\triangle B|)$ time per symmetric-difference query on indexed lists $A,B$?
    Such a structure would reduce the repeated index-construction cost in the terminal-edge algorithm and could also be applied to the fixed-prefix reductions.

    \item \textbf{The middle-path extension barrier.}
    Equation~(\ref{eq:p5-middle-product}) shows that explicit enumeration of all middle-path extension pairs processes $p_5(G)+5c_5(G)$ candidates.
    On the balanced blow-ups of $C_5$ constructed in Section~\ref{sec:p5general}, $p_5(G)=0$ and $c_5(G)=(m/5)^{5/2}$, yielding an $\Omega(m^{5/2})$ lower bound for this explicit product enumeration.
    Can an algorithm organized around the middle $P_3$ report valid endpoint pairs while avoiding the enumeration of entire rejected products, thereby achieving subquadratic additive overhead without the terminal-edge residual construction?
\end{enumerate}

\end{document}